\documentclass[12pt]{article}
\usepackage[a4paper,margin=2.4cm]{geometry}
\usepackage{newtxtext,newtxmath}

\usepackage{booktabs,threeparttable,array,longtable}
\usepackage{graphicx}
\usepackage{microtype}
\usepackage[hidelinks]{hyperref}
\usepackage{lineno}
\usepackage{enumitem}
\usepackage[authoryear,round]{natbib}
\graphicspath{{figures/}}

\title{GLAT-CN: Nationwide Validation of the Chinese Generative AI Literacy Assessment Test among Higher Education Students}

\author{
Lixiang Yan$^{1,*}$,
Xiu Guan$^{1}$,
Yingqun Liu$^{1}$,
Xue Yang$^{1}$,
Songjie Huang$^{1}$,
Qi Wu$^{1}$,\\
Yueqiao Jin$^{2,*}$,
Wen Wen$^{1}$,
Ruiling Ma$^{3}$
Dragan Gasevic$^{4}$,
Xibin Han$^{1}$
\\[0.6em]
$^{1}$Tsinghua University, Beijing, China.\\
$^{2}$Monash University, Melbourne, VIC, Australia.\\
$^{3}$Yunnan Normal University, Kunming, Yunnan, China.\\
$^{4}$The University of Hong Kong, Hong Kong SAR, China.
\\[0.6em]
$^{*}$Corresponding authors:\\
Lixiang Yan (\href{mailto:lixiangyan@tsinghua.edu.cn}{lixiangyan@tsinghua.edu.cn});\\
Yueqiao Jin (\href{mailto:ariel.jin@monash.edu}{ariel.jin@monash.edu})
}

\date{}

\begin{document}
\maketitle

\begin{abstract}
Performance-based measures of generative AI literacy are needed to distinguish demonstrated knowledge and judgement from self-reported confidence or use. This study validated the Simplified Chinese version of the Generative AI Literacy Assessment Test (GLAT-CN) in a nationally representative, regionally stratified higher-education survey in China. The primary analytic sample comprised 312,329 students from 271 institutions, with approximately balanced representation across eastern, central, north-eastern, and western China. GLAT-CN showed strong internal consistency (KR-20=.862) and 2PL marginal reliability (.863), with highly stable estimates across alternative response-quality rules and random sample halves. An admissible categorical one-factor model supported a broad general-score interpretation, while the 2PL model provided good fit (CFI=.950, RMSEA=.062, SRMR=.052) and interpretable item parameters. No item met the prespecified practical differential item functioning criterion across gender, first-generation status, study stage, discipline, AI-course exposure, or university type. Relations with theoretically relevant survey variables further supported score interpretation: GLAT-CN was positively associated with learning-application breadth ($\rho=.220$) and negatively associated with perceived learning burden ($\rho=-.331$), while students reporting required AI coursework scored higher than students reporting no AI course ($d=.227$). Taken together, the findings provide strong evidence for GLAT-CN as a reliable, scalable performance-based measure of demonstrated generative AI literacy for group-level research and educational evaluation in Chinese higher education.
\end{abstract}

\noindent\textbf{Keywords:} Generative AI literacy; performance-based assessment; Chinese validation; item response theory; differential item functioning; higher education

% \linenumbers

\section{Introduction}

Generative artificial intelligence has made the ability to understand, evaluate, and use AI systems a practical higher-education requirement. Students increasingly use systems that generate explanations, images, code, summaries, feedback, and other academic content, yet fluent output does not itself establish factual accuracy, appropriate attribution, privacy protection, or sound judgement \citep{kasneci2023,tlili2023,lo2023,farrokhnia2024,unesco2023}. Higher-education institutions therefore need measures that can distinguish demonstrated generative AI literacy from access, frequency of use, confidence, or willingness to adopt AI tools \citep{crompton2023,bearman2023,chan2023,miao2021}.

AI literacy is commonly conceptualised as a set of competencies for understanding, using, evaluating, and communicating about AI in critical and ethical ways \citep{long2020,ng2021,laupichler2022,carolus2023}. Generative AI literacy extends this concern to probabilistic content-generating systems and the judgements required to use them responsibly. Existing measurement research has relied heavily on self-report instruments, which are informative for perceived competence, attitudes, anxiety, and behavioural intentions but do not directly establish whether respondents can identify correct or responsible courses of action \citep{hornberger2023,laupichler2023,chiu2024,lintner2024}. Performance-based assessment offers a complementary approach by scoring demonstrated responses to standardised tasks or scenarios rather than asking respondents to rate their own capability.

The Generative AI Literacy Assessment Test (GLAT) was developed as an objective, performance-based assessment for higher education \citep{jin2025}. Its 20 four-option items require respondents to select correct answers to scenarios and questions covering knowledge and understanding, use and application, evaluation and creation, and ethics. The original validation combined expert review, pilot testing, classical item analysis, confirmatory factor analysis, item response modelling, and an AI-assisted task criterion. The resulting total score was intended to represent demonstrated generative AI knowledge and judgement under standardised assessment conditions. This performance-based interpretation is narrower than authentic open-ended interaction with a live generative AI system, but it provides a scalable way to assess demonstrated literacy without relying on self-appraisal.

A Chinese version is important because language and educational context can alter how assessment items function. Translation can change reading demands, technical familiarity, distractor plausibility, or the cues respondents use to identify the keyed answer. Test-adaptation standards consequently emphasise the need to re-establish validity evidence in the target population rather than assume that evidence from a source-language instrument transfers automatically \citep{itc2018,vandevijver1996,beaton2000,sousa2011,sireci1998}. GLAT-CN is the Simplified Chinese version of the GLAT, a performance-based assessment designed to measure demonstrated generative AI literacy. For GLAT-CN, the relevant question is whether the translated 20-item form provides reliable, structurally defensible, and sufficiently comparable measurement across major student groups in Chinese higher education.

China also provides a substantively important context for validation because generative AI adoption has expanded rapidly across a large and diverse higher-education system. A national validation can test whether the same assessment functions across regions, disciplines, study stages, institution types, and different levels of formal AI-course exposure. Very large samples provide precise item and subgroup estimates, although statistical significance alone becomes less informative when even negligible departures can be detected. In such settings, validity decisions should integrate effect size, model admissibility, item parameter plausibility, conditional precision, and consistency across complementary analyses \citep{cronbachmeehl1955,messick1995,borsboom2004,kane2013,aera2014}.

The present study validates GLAT-CN using a nationally representative, regionally stratified survey of Chinese higher-education students. The survey obtained 318,620 complete and scorable GLAT-CN responses from 273 institutions, with approximately balanced contributions from eastern, central, north-eastern, and western China; the primary response-quality procedure retained 312,329 students from 271 institutions. The original English GLAT sample of 345 respondents was retained as a historical reference to the source instrument. Because the English and Chinese administrations occurred at different points in a period of rapid change in generative AI capabilities, exposure, and higher-education use, the English sample was not treated as a concurrent cross-language equivalence sample.

The study evaluates whether GLAT-CN can support a general performance-based score for generative AI literacy in Chinese higher education. Evidence is drawn from score reliability and stability, categorical factor structure, Rasch and item response models, conditional test information, item fit and local dependence, differential item functioning across six student groupings, and theoretically relevant relations with generative AI experience, learning applications, perceived burden, use intentions, and AI-course exposure. The central contribution is a large-scale national validation of the Chinese GLAT that establishes where the total score performs well and how it can be used as an objective complement to self-report measures of AI literacy.

\section{Background}

\subsection{Generative AI literacy as demonstrated performance}

Generative AI literacy is broader than familiarity with particular tools. Established AI-literacy frameworks encompass recognising AI, understanding basic mechanisms and limitations, applying AI appropriately, evaluating outputs and consequences, and acting ethically \citep{long2020,ng2021}. GLAT operationalises these competencies through standardised, keyed items concerning generative AI concepts, applications, evaluation and creation, and ethics \citep{jin2025}. GLAT-CN retains this measurement target for Chinese higher education.

In this study, \emph{performance-based} refers to demonstrated performance on scored assessment items rather than self-reported capability. A respondent receives credit by identifying the keyed answer to a knowledge or scenario-based judgement item. This differs from scales that ask respondents how competent, confident, frequent, or comfortable they believe themselves to be. It also differs from an authentic simulation in which a learner interacts iteratively with a live generative AI system. GLAT-CN therefore provides an objective performance-based measure of demonstrated knowledge and judgement, while open-ended interaction traces remain a complementary form of performance evidence.

The distinction is important for construct validity. Reported frequency, satisfaction, trust, or self-rated proficiency may correlate with demonstrated literacy, but none is definitionally equivalent to correct performance on assessment items. A performance-based measure can therefore show meaningful relations with experience while remaining differentiated from self-perceptions and attitudes. This distinction is consistent with the broader movement from self-report-only AI literacy measurement towards objective knowledge and judgement tests \citep{hornberger2023,laupichler2023,chiu2024,lintner2024}.

\subsection{Validity evidence for the GLAT-CN total score}

Validity concerns the interpretation and use of scores rather than a permanent property attached to a test \citep{messick1995,kane2013,aera2014}. For GLAT-CN, the principal interpretation is that higher total scores indicate stronger demonstrated generative AI knowledge and judgement across the 20-item content blueprint among Chinese higher-education students. The intended primary uses are population research, programme evaluation, and low-stakes group comparison. The validity argument therefore requires evidence that the total score is scored consistently, internally coherent, psychometrically interpretable, sufficiently precise for its intended use, and not materially distorted across major student groupings.

Internal consistency is necessary but does not by itself establish a defensible total score. KR-20 estimates the consistency of dichotomously scored items in a given population, while factor and item response models evaluate whether the response structure is compatible with a common score interpretation \citep{crocker1986,sijtsma2009,dunn2014,mcneish2018}. Categorical confirmatory factor analysis is appropriate for binary or ordinal indicators and allows direct evaluation of one-factor and multidimensional representations \citep{flora2004,li2016,brown2015}. Bifactor and correlated-domain models can clarify whether content clusters justify separate scores, but improved numerical fit is not interpretable when factor correlations exceed admissible bounds, loadings become extreme, or standard errors cannot be estimated \citep{reise2012,rodriguez2016}. Conventional global-fit criteria are therefore treated as guides rather than mechanical pass--fail rules \citep{hu1999}.

Item response theory adds information about the quality and precision of individual items and the total test. The Rasch model constrains discrimination to be equal, the two-parameter logistic (2PL) model permits discrimination to vary, and the three-parameter logistic (3PL) model adds a lower asymptote that is commonly interpreted in relation to guessing \citep{hambleton1993,chalmers2012}. Model selection should consider fit, information criteria, convergence, and parameter plausibility. Conditional information is especially important because a test may measure well around the centre of a proficiency distribution while providing less precision at its extremes.

Item-fit and local-dependence diagnostics provide further evidence about whether particular items depart from the retained model. RMSD summarises discrepancies between observed and model-expected response functions, while Yen's Q3 quantifies residual association between item pairs after conditioning on the estimated trait \citep{kohler2020,yen1984,chenthi1997}. Such diagnostics identify concentrated areas for item review; they do not, by themselves, identify whether the source is content overlap, wording, distractor behaviour, or another response process.

\subsection{Comparability across Chinese higher-education groups}

Differential item functioning (DIF) is central to evaluating whether GLAT-CN supports group comparisons within its intended population. Logistic DIF models test whether respondents with comparable rest scores have different probabilities of answering an item correctly across groups, while practical effect-size criteria prevent extremely large samples from converting negligible differences into substantive fairness concerns \citep{swaminathan1990,jodoin2001,zumbo1999}. The present study evaluates DIF across gender, first-generation status, study stage, discipline, AI-course exposure, and university type. Absence of practically meaningful DIF across these groupings would provide direct evidence that the same total-score interpretation can be used broadly across the sampled Chinese higher-education population.

Formal cross-language equivalence requires a different design. Measurement-invariance and cross-language DIF analyses are most interpretable when language groups are sampled under sufficiently aligned temporal, educational, and administrative conditions \citep{meredith1993,vandenberg2000,millsap2004,putnick2016,sass2011,wu2016,chen2007}. The original English GLAT sample and the present Chinese national survey were collected at different times. During that interval, generative AI systems, student exposure, institutional policy, and AI education changed rapidly, creating a plausible cohort and exposure-period confound. The English sample is therefore used only as a historical benchmark to the source instrument, not as evidence for or against the validity of GLAT-CN and not for direct score equating.

\subsection{Relations with theoretically relevant survey variables}

Relations with other variables provide an additional source of validity evidence when those variables are interpreted according to what they actually measure. Greater duration of generative AI use, broader application across learning activities, and formal AI-course exposure can plausibly accompany greater opportunities to acquire relevant knowledge. Prior higher-education research has shown that structured AI-literacy instruction can increase conceptual understanding \citep{kong2021}. Volitional use and continued-use intentions may also accompany engagement. Perceived burden may be lower among students who can navigate generative AI tasks more effectively, although cross-sectional associations cannot determine direction of influence.

Self-rated proficiency, satisfaction, and trust are conceptually different. Strong correspondence with these variables is not required for a performance-based measure because they represent perceptions or attitudes rather than demonstrated correctness. A near-zero relation with self-rated proficiency, for example, can provide discriminant evidence that an objective test is not merely reproducing confidence. Known-groups differences by AI-course exposure can provide additional validity evidence, while remaining descriptive because course participation is not randomised.

The validation framework leads to four research questions:

\begin{enumerate}[label=\textbf{RQ\arabic*.},leftmargin=*]
\item What score distributions, item characteristics, reliability estimates, and response-quality sensitivities characterise GLAT-CN among Chinese higher-education students?
\item To what extent do categorical factor models, Rasch, 2PL and 3PL comparisons, item-fit diagnostics, local-dependence checks, and conditional information support interpretation of a GLAT-CN total score?
\item Do GLAT-CN items function comparably across major demographic and educational groupings within Chinese higher education?
\item How are GLAT-CN scores related to generative AI use, learning-application breadth, perceived burden, use intentions, and AI-course exposure, and what do these relations imply for score interpretation?
\end{enumerate}

\section{Method}

\subsection{Design and participants}

The study used a cross-sectional national survey of higher-education students in China. The sampling design was nationally representative and regionally stratified, with approximately balanced allocation across four macro-regions. The survey yielded 318,620 complete and scorable GLAT-CN response sets from 273 higher-education institutions. After application of the primary response-quality procedure, the analytic sample comprised 312,329 students from 271 institutions. Data collection occured nationwide between ANONYMIZED date to ANONYMIZED date across 31 provincial-level regions in mainland China. The study was approved by the ANONYMIZED University (Project No. ANONYMIZED). Participants provided electronic informed consent before completing the questionnaire. Participation was voluntary.

Regional representation remained approximately balanced in the primary sample: 26.8\% of students were from eastern China, 26.7\% from central China, 23.6\% from north-eastern China, and 22.9\% from western China. Women comprised 54.0\% of the sample, 89.4\% were younger than 22 years, and 51.8\% identified as first-generation university students. Students in the first, second, third, fourth, and fifth years represented 41.4\%, 24.6\%, 19.6\%, 13.3\%, and 1.2\%, respectively. Engineering accounted for 36.9\% of students, science for 13.7\%, and management for 8.3\%, with the remaining students distributed across 11 other disciplinary categories. Approximately 7.8\% attended institutions identified as Double First-Class universities.

% The original English GLAT validation sample was used as a historical reference to the source instrument \citep{jin2025}. It was not used to test Chinese-English measurement invariance, DIF, or score equating because the English and Chinese administrations were non-concurrent. Given the rapid evolution of generative AI systems and educational exposure between the two administrations, any observed sample difference could reflect language, cohort, exposure period, curriculum, or other contextual changes. The primary validation inference was therefore based on the Chinese national survey.

\subsection{GLAT-CN instrument}

GLAT-CN comprised the 20 four-option items of the original GLAT in Simplified Chinese, with one keyed response per item. The Chinese form retained one-to-one correspondence with the original item structure, response options, content blueprint, and scoring key. Items 1--8 addressed knowledge and understanding, Items 9--11 use and application, Items 12--15 evaluation and creation, and Items 16--20 ethics. Correct responses received one point and incorrect responses zero, producing a total score from 0 to 20.

The original GLAT was developed through concept mapping, expert review, pilot testing, classical item analysis, confirmatory factor analysis, item response modelling, and an external AI-assisted task study \citep{jin2025}. GLAT-CN retained this established content basis while requiring new psychometric evidence for use in Chinese higher education. The four content areas were treated as components of the test blueprint rather than presumed reportable subscores.

The original English GLAT was translated into Simplified Chinese to develop GLAT-CN. An initial translation of the assessment instructions, item stems, and response options was generated using OpenAI GPT-5. The AI-generated translation was treated as an initial translation draft and was subsequently subjected to expert review. Two bilingual experts with expertise in generative AI and education reviewed the complete Chinese version against the original English instrument, focusing on semantic accuracy, conceptual equivalence, disciplinary terminology, linguistic clarity, and suitability for Chinese higher education. The experts revised the translated wording where necessary while preserving the construct represented by each original item, its response options, and the intended correct answer. Both experts reviewed and approved the final translated version before survey administration. Accordingly, GLAT-CN preserved the original GLAT's construct framework, assessment structure, item content, response format, and scoring scheme, with linguistic adaptation undertaken to support accurate interpretation by Chinese-speaking higher education students.

\subsection{Score construction and response-quality processing}

GLAT-CN totals were calculated directly from the 20 item responses using the Chinese scoring key. Response strings were normalised for spacing and punctuation. All 318,620 completed response sets mapped to the scoring key and produced totals within the possible 0--20 range.

The primary response-quality procedure used total survey completion time. Research on computer-based assessment indicates that unusually rapid responding can be associated with low-effort or rapid-guessing behaviour, while acknowledging that total completion time is less diagnostic than item-level timing \citep{wise2005,wise2017}. Completion times below the 0.5th percentile or above the 99.5th percentile were removed, the retained times were log-transformed, and observations beyond 3 SD of the trimmed log-time distribution were screened out. Responses completed faster than one-third of the overall median were also excluded. The empirical percentile bounds were 111 and 2,432 seconds, the median completion time was 343 seconds, and the one-third-median threshold was 114.3 seconds. The combined primary procedure retained 312,329 students, or 98.0\% of completed and scorable responses.

Three sensitivity samples evaluated the stability of conclusions to alternative response-quality decisions. A stricter 2-SD procedure retained the same percentile and one-third-median steps but changed the log-time threshold from 3 SD to 2 SD, retaining 304,216 students. An all-response analysis retained all 318,620 scorable cases. An alternative fixed-time sensitivity required at least 180 seconds and a longest identical-option string shorter than 15, retaining 236,754 students. The 3-SD procedure remained primary because it was the survey's principal response-quality rule; the sensitivity analyses tested whether psychometric conclusions depended materially on that choice.

\subsection{RQ1 analysis: score quality, reliability, and stability}

Classical score and item analyses addressed RQ1 in the primary and sensitivity samples. Analyses reported the total-score mean, standard deviation, range, skewness, floor and ceiling percentages, KR-20, and standard error of measurement. Item analyses reported proportion correct, corrected item-total correlation, and KR-20 if each item were deleted. Content-area means, standard deviations, and KR-20 coefficients were calculated to evaluate whether separate reporting of the four blueprint areas was psychometrically defensible.

Two deterministic random halves of the primary national sample provided an additional stability check. Because the Chinese sample was very large, interpretation prioritised effect magnitude and consistency across samples rather than statistical significance alone. Response-quality sensitivity was evaluated through changes in sample retention, score location, dispersion, reliability, floor and ceiling rates, and one-factor fit.

\subsection{RQ2 analysis: internal structure, item response models, and precision}

Categorical confirmatory factor analysis evaluated the internal structure of the 20 binary items. Models were estimated with weighted least squares means and variance adjustment, theta parameterisation, and standardised latent variables in \texttt{lavaan} 0.7-2 \citep{rosseeel2012}. Candidate models comprised a single general factor, four correlated content factors, and a bifactor model with one general factor and four orthogonal content-specific factors. The one-factor model was repeated in the 2-SD sensitivity sample. Reported fit indices included scaled chi-square, CFI, TLI, RMSEA with its 90\% confidence interval, and SRMR. A model was classified as non-admissible when standard errors were unavailable, a standardised loading was outside its permissible range, or a latent correlation exceeded 1.0.

Rasch, 2PL, and 3PL models were compared in \texttt{mirt} 1.47 \citep{chalmers2012}. Evaluation included log likelihood, parameter count, AIC, BIC, limited-information $C_2$, RMSEA with a 90\% confidence interval, SRMR, CFI, TLI, convergence, and the substantive plausibility of discrimination, difficulty, and lower-asymptote estimates. A separate marginal maximum-likelihood 2PL estimation using 31-point Gauss-Hermite quadrature provided item parameters, expected-a-posteriori proficiency estimates, marginal reliability, test information, and conditional standard error.

RMSD and Yen's Q3 were used to examine item fit and local dependence \citep{kohler2020,yen1984,chenthi1997}. Q3 values above .20 were treated as review flags. A diagnostic flag did not automatically imply item deletion because elevated residual dependence can arise from several sources and requires substantive interpretation.

\subsection{RQ3 analysis: differential item functioning within China}

Nested logistic regressions evaluated DIF for every item across six student groupings. The baseline model predicted each item response from the rest score, the uniform-DIF model added group indicators, and the non-uniform-DIF model added interactions between the rest score and group indicators. Grouping variables were gender, first-generation status, study stage, discipline, AI-course exposure, and university type. Benjamini-Hochberg adjustment controlled the false discovery rate within each grouping \citep{benjamini1995}. An item received a practical review flag only when the minimum adjusted $q$ was below .01 and the combined DIF increment in Nagelkerke $R^2$ was at least .01. This joint rule was selected to distinguish practically meaningful item functioning from statistically detectable but negligible differences in the very large sample.

\subsection{RQ4 analysis: relations with other survey variables}

RQ4 used variables collected in the same national student survey. These comprised number of generative AI models previously used, ordinal duration and frequency of use, satisfaction, trust in generated content, self-rated proficiency, number of learning applications reported, perceived learning burden, a two-item volitional-use mean, a two-item continued-use and exploration mean, and exposure to no, elective, or required AI general-education coursework. Breadth indicators counted non-empty selected options, and ordinal indicators retained their recorded ordering. The two short composites were treated as pragmatic survey indicators rather than independently validated scales.

Spearman correlations were reported with approximate Fisher-transformed 95\% confidence intervals and false-discovery-rate-adjusted $p$ values. A multiple regression standardised the GLAT-CN outcome and all continuous or ordinal predictors, included demographic, study-stage, course, region, institution-type, and discipline covariates, and used institution-cluster-robust standard errors across 271 institutions. Known-groups analyses reported course-group means, standard deviations, and Cohen's $d$ relative to students reporting no AI course. A one-way random-intercept model estimated the proportion of score variance occurring between institutions.

These analyses were interpreted as convergent, discriminant, and known-groups validity evidence rather than causal effects. The unit of analysis was the student, with institutional dependence addressed through cluster-robust errors or a random intercept. Because course exposure was not randomised and all variables were observed cross-sectionally, course-group differences were not interpreted as estimates of instructional impact.

\section{Results}

\subsection{RQ1: score quality, reliability, and response-quality stability}

The primary response-quality procedure retained 312,329 of 318,620 completed and scorable responses (98.0\%) and 271 of the 273 participating institutions. The stricter 2-SD sensitivity retained 304,216 responses (95.5\%), whereas the alternative 180-second and long-string screen retained 236,754 responses (74.3\%). The primary analysis therefore preserved nearly the entire national sample while excluding the most extreme completion-time observations.

\begin{figure}[ht]
\centering
\includegraphics[width=.78\linewidth]{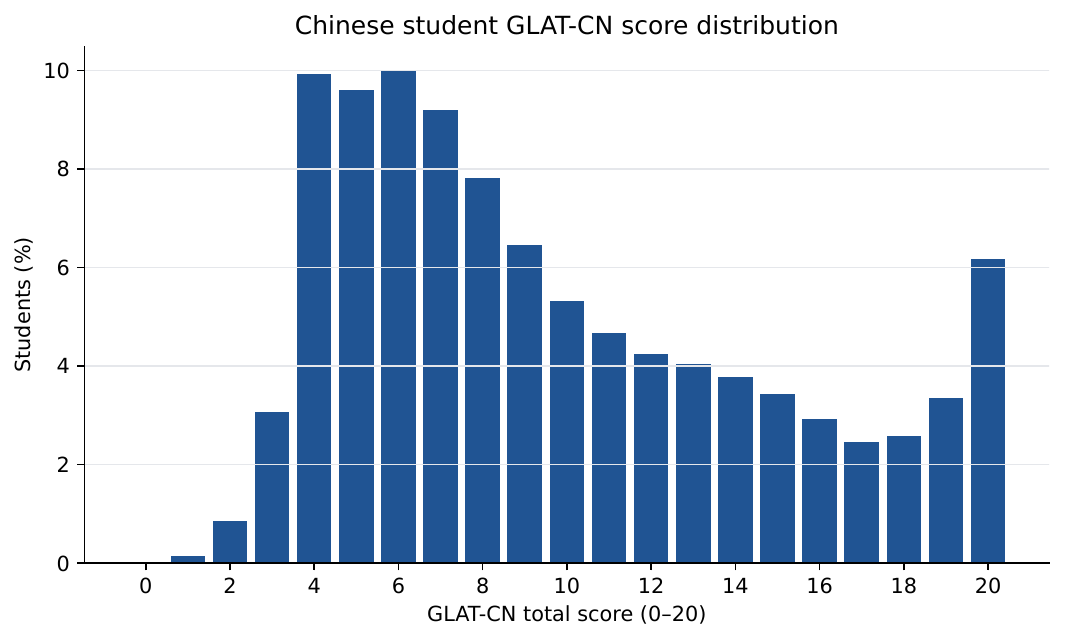}
\caption{GLAT-CN total-score distribution under the primary response-quality procedure.}
\label{fig:score}
\end{figure}

GLAT-CN scores spanned the full 0--20 range, with $M=9.78$, $SD=5.07$, and skewness of .615. The floor rate was .01\% and the ceiling rate 6.16\%, indicating broad differentiation across most of the score range. Figure~\ref{fig:score} presents the distribution.

The total-score results were highly stable across the primary, 2-SD, and all-response analyses. Means were 9.78, 9.68, and 9.73, respectively, and KR-20 coefficients were .862, .860, and .862 (Table~\ref{tab:score}). The corresponding standard errors of measurement were all approximately 1.89 raw-score points. The alternative fixed-time rule produced a higher mean of 11.23 because it removed a substantially larger proportion of faster responses, but reliability remained similar at .856.

\begin{table}[ht]
\centering
\caption{Score and reliability sensitivity to response-quality rules}
\label{tab:score}
\begin{threeparttable}
\small
\begin{tabular}{lrrrrrr}
\toprule
Sample & $N$ & Mean & SD & KR-20 & SEM & Ceiling (\%) \\
\midrule
Primary 3-SD procedure & 312,329 & 9.78 & 5.07 & .862 & 1.89 & 6.16 \\
Two-SD sensitivity & 304,216 & 9.68 & 5.05 & .860 & 1.89 & 6.08 \\
All scorable responses & 318,620 & 9.73 & 5.07 & .862 & 1.89 & 6.08 \\
Alternative 180-second screen & 236,754 & 11.23 & 4.94 & .856 & 1.88 & 8.11 \\
\bottomrule
\end{tabular}
\begin{tablenotes}[flushleft]\footnotesize
\item SEM denotes standard error of measurement.
\end{tablenotes}
\end{threeparttable}
\end{table}

The primary total score showed strong internal consistency. Proportions correct ranged from .255 for Item 2 to .755 for Item 1, and corrected item-total correlations ranged from .197 for Item 1 to .630 for Item 17. Deleting any single item changed KR-20 by no more than .002, indicating that the high total-score consistency was not dependent on one item. The four blueprint-area KR-20 coefficients were lower (.609 for knowledge and understanding, .542 for use and application, .605 for evaluation and creation, and .685 for ethics), supporting use of the total score rather than separate content-area scores.

The random-half analysis provided an additional replication of score stability. The two halves contained 156,165 and 156,164 students, with means of 9.79 and 9.77, standard deviations of 5.08 and 5.06, and KR-20 coefficients of .862 and .861. Total-score properties were therefore highly consistent across independent partitions of the national sample.

\subsection{RQ2: internal structure, item response models, and precision}

The categorical one-factor model was admissible and provided an adequate broad representation of the 20-item response structure for total-score interpretation. In the primary sample, CFI was .923, TLI .914, RMSEA .066 (90\% CI [.066, .067]), and SRMR .074 (Table~\ref{tab:factor}). The stricter 2-SD sample yielded nearly identical values (CFI=.920, TLI=.910, RMSEA=.067, SRMR=.075), indicating that the structural result was stable to response-quality decisions.

\begin{table}[ht]
\centering
\caption{Categorical confirmatory factor analysis results}
\label{tab:factor}
\begin{threeparttable}
\small
\begin{tabular}{llrrrrl}
\toprule
Sample & Model & CFI & TLI & RMSEA & SRMR & Admissible \\
\midrule
Primary & One factor & .923 & .914 & .066 & .074 & Yes \\
Primary & Four-domain & .925 & .914 & .066 & .073 & No \\
Primary & Bifactor & -- & -- & -- & .064 & No \\
Two-SD sensitivity & One factor & .920 & .910 & .067 & .075 & Yes \\
\bottomrule
\end{tabular}
\begin{tablenotes}[flushleft]\footnotesize
\item The four-domain model was non-admissible because at least one estimated factor correlation exceeded 1.0. The bifactor model did not yield usable standard errors and contained extreme loadings, so its global fit indices were not interpreted.
\end{tablenotes}
\end{threeparttable}
\end{table}

The multidimensional alternatives did not provide a defensible basis for separate content scores. Factor correlations in the four-domain model ranged from .940 to 1.040, with three estimates exceeding 1.0. The bifactor model converged numerically but did not yield an invertible information matrix or usable standard errors and contained extreme loadings. In combination with the strong total-score reliability, these findings supported treating the four content areas as a coverage blueprint within a broad general GLAT-CN score rather than as independent psychometric scales.

The 2PL model provided good fit and substantially improved on Rasch while retaining interpretable item parameters. Rasch fit was CFI=.881, TLI=.880, RMSEA=.090, and SRMR=.108, compared with CFI=.950, TLI=.945, RMSEA=.062, and SRMR=.052 for the 2PL (Table~\ref{tab:irt}). The 2PL also reduced AIC from 7,171,516 to 7,010,826 and BIC from 7,171,739 to 7,011,252. Independent 2PL estimation produced discrimination parameters from .408 to 2.602, difficulty parameters from $-2.585$ to 1.341, and marginal reliability of .863.

\begin{table}[ht]
\centering
\caption{GLAT-CN item response model comparison}
\label{tab:irt}
\begin{threeparttable}
\small
\begin{tabular}{lrrrrrrr}
\toprule
Model & Parameters & AIC & BIC & RMSEA & SRMR & CFI & TLI \\
\midrule
Rasch & 21 & 7,171,516 & 7,171,739 & .090 & .108 & .881 & .880 \\
2PL & 40 & 7,010,826 & 7,011,252 & .062 & .052 & .950 & .945 \\
3PL & 60 & 6,866,906 & 6,867,545 & .049 & .047 & .972 & .964 \\
\bottomrule
\end{tabular}
\begin{tablenotes}[flushleft]\footnotesize
\item The 3PL improved numerical fit but estimated lower asymptotes from .001 to .689. The 2PL was retained because it combined good fit with more readily interpretable parameters for the intended assessment use.
\end{tablenotes}
\end{threeparttable}
\end{table}

The 3PL produced the most favourable global fit statistics but less plausible lower-asymptote estimates for a common four-option format. Its mean lower asymptote was .155, with item estimates ranging from .001 to .689. The 2PL was therefore retained as the operational model because it captured substantial discrimination heterogeneity, fitted the data well, and avoided relying on extreme lower-asymptote parameters whose substantive meaning was unclear.

\begin{figure}[ht]
\centering
\includegraphics[width=.76\linewidth]{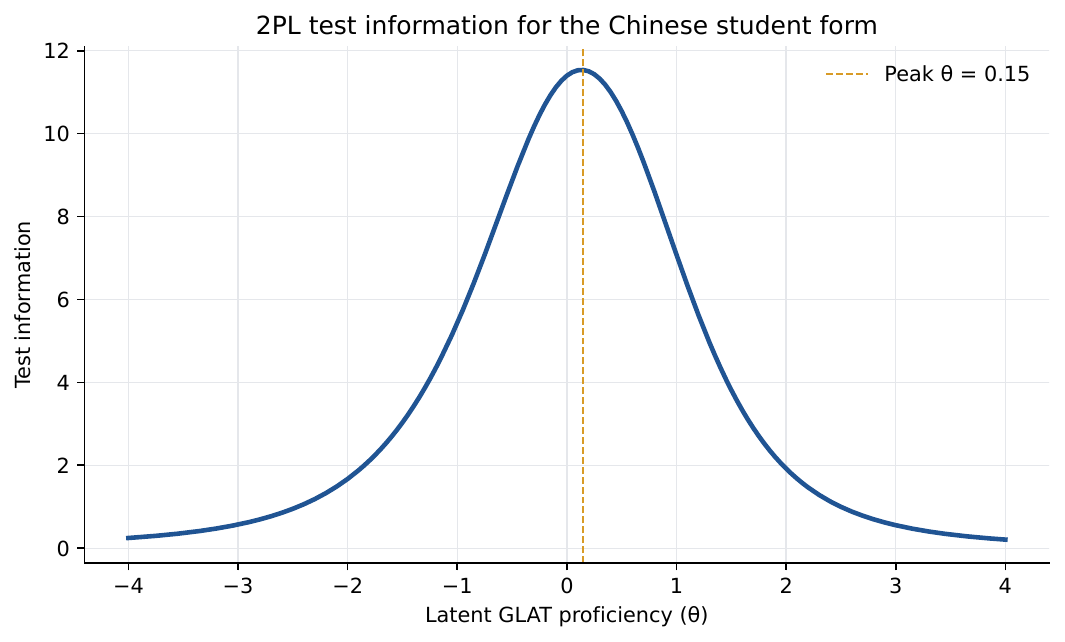}
\caption{Test information for the retained GLAT-CN 2PL model.}
\label{fig:info}
\end{figure}

The retained 2PL provided its greatest precision around the centre of the proficiency distribution. Test information peaked at $\theta=.15$, where the conditional standard error was lowest (Figure~\ref{fig:info}). Information declined towards both extremes, as expected for a 20-item instrument. The marginal reliability of .863 and the central-range information profile together supported reliable group-level measurement across the proficiency range represented by most students in the national sample.

Local-dependence departures were concentrated rather than widespread. Among the 190 possible item pairs, three pairs (1.6\%) exceeded the Q3 review threshold of .20: Items 13--18 (.279), Items 6--18 (.248), and Items 6--13 (.239). Mean Q3 was $-.039$. The largest RMSD values were .177 for Item 18, .170 for Item 6, .146 for Item 13, and .117 for Item 2. These diagnostics identified a small cluster for future item review while leaving the overall total-score evidence intact.

\subsection{RQ3: differential item functioning within China}

No GLAT-CN item met the combined statistical and practical DIF review rule in any of the six subgroup analyses. Maximum increments in Nagelkerke $R^2$ were .0045 for gender, .0009 for first-generation status, .0067 for study stage, .0074 for discipline, .0037 for AI-course exposure, and .0042 for university type. Every maximum was below the prespecified .01 practical-effect threshold.

This result was notable given the precision afforded by more than 300,000 respondents. Statistically detectable item differences could occur at very small effect sizes, yet none reached the practical review criterion. The findings therefore provided favourable item-level comparability evidence across the major demographic and educational groupings tested in the national sample.

\subsection{RQ4: relations with other survey variables}

The pattern of relations with other survey variables was theoretically differentiated and consistent with GLAT-CN measuring demonstrated literacy rather than general AI enthusiasm or self-confidence. GLAT-CN correlated positively with learning-application breadth ($\rho=.220$, approximate 95\% CI [.217, .223]), continued-use and exploration intention ($\rho=.132$, [.129, .136]), volitional use ($\rho=.127$, [.124, .131]), duration of use ($\rho=.126$, [.122, .129]), number of models used ($\rho=.082$, [.078, .085]), and use frequency ($\rho=.069$, [.065, .072]). Perceived learning burden showed a larger negative relation ($\rho=-.331$, [$-.334$, $-.328$]). Self-rated proficiency was essentially unrelated to GLAT-CN ($\rho=-.004$, [$-.008$, $-.001$]), while satisfaction ($\rho=-.067$) and trust ($\rho=-.052$) showed small negative associations.

The adjusted model preserved the most substantively relevant relations. A one-SD difference in learning-application breadth was associated with .129 SD higher GLAT-CN (95\% CI [.123, .134]), while a one-SD difference in perceived burden was associated with .308 SD lower GLAT-CN ([$-.317$, $-.300$]). Adjusted coefficients were .111 for volitional use ([.103, .119]), .088 for continued use ([.080, .095]), and .084 for duration ([.079, .089]). The full model accounted for 21.1\% of individual GLAT-CN score variance.

Known-groups evidence was also consistent with the expected ordering by formal AI-course exposure. Students reporting no AI general-education course had $M=9.43$ ($SD=4.87$), elective-course students had $M=9.73$ ($SD=5.10$), and required-course students had $M=10.57$ ($SD=5.39$). Relative to the no-course group, Cohen's $d$ was .061 for elective-course students and .227 for required-course students. Institution-cluster-robust adjusted differences were .094 SD (95\% CI [.072, .116]) for elective courses and .136 SD ([.112, .160]) for required courses.

The one-way random-intercept model produced an institutional ICC of .042 across 271 institutions. Approximately 4.24\% of observed score variance was between institutions and 95.76\% within institutions. This clustering estimate supported the use of institution-adjusted uncertainty in the regression analyses while showing that GLAT-CN differentiated students extensively within the broad national institutional sample.

\section{Discussion}

\subsection{Validity of GLAT-CN for Chinese higher education}

This national validation provides converging evidence that GLAT-CN is a reliable and psychometrically defensible performance-based measure of generative AI literacy for group-level research and educational evaluation in Chinese higher education. The evidence was consistent across several complementary sources: strong classical and IRT reliability, highly stable results under alternative response-quality rules and random sample halves, an admissible general-factor representation, good 2PL fit with interpretable parameters, concentrated rather than widespread local dependence, no practically meaningful DIF across six major student groupings, and theoretically informative relations with generative AI learning applications, burden, use experience, intentions, and AI-course exposure. Taken together, these findings support the GLAT-CN total score as a scalable measure of demonstrated generative AI knowledge and judgement in its intended Chinese higher-education population.

The national sampling design strengthens this conclusion. The primary analysis included 312,329 students from 271 institutions, with approximately one quarter of respondents drawn from each of eastern, central, north-eastern, and western China. This regionally stratified coverage provides a substantially broader evidential base than a single-institution or convenience-sample validation and allows the psychometric interpretation to be evaluated across diverse educational settings. The absence of practical DIF across gender, first-generation status, study stage, discipline, course exposure, and university type further indicates that the total-score interpretation was not driven by one major demographic or educational subgroup.

The performance-based character of GLAT-CN is also important. The score is based on whether students select correct responses to standardised knowledge and scenario-based judgement items rather than how competent they believe themselves to be. The near-zero relation with self-rated proficiency is therefore not evidence against the instrument; it reinforces the distinction between demonstrated literacy and self-perception. This distinction addresses a central limitation of self-report-only AI-literacy measurement and gives GLAT-CN a useful role as an objective complement to surveys of confidence, attitude, trust, and technology use \citep{hornberger2023,laupichler2023,chiu2024,lintner2024}.

\subsection{Strong score consistency and stable response-quality conclusions}

GLAT-CN showed strong and highly reproducible total-score consistency. KR-20 was .862 in the primary sample and .860--.862 across the principal alternative response-quality samples, while 2PL marginal reliability was .863. The two random halves produced almost identical means, standard deviations, and reliability coefficients. These estimates indicate that the observed reliability was not an artefact of one cleaning threshold or one particular partition of the national sample.

The primary response-quality procedure also retained 98.0\% of completed and scorable responses. Tightening the log-time threshold from 3 SD to 2 SD removed an additional 8,113 students but changed the mean by only .10 points, KR-20 by .002, and one-factor CFI by .003. This stability is favourable because it shows that the main psychometric conclusions do not depend on a narrow response-time decision. The alternative 180-second rule produced a substantially different mean because it excluded more than one quarter of responses, which supports retaining the less restrictive primary rule for national survey analysis.

\subsection{Internal structure and item response evidence}

The structural results support a broad GLAT-CN total score. The one-factor CFA was admissible and stable across response-quality samples, although fit was approximate rather than perfect. For an assessment intentionally spanning knowledge, application, evaluation, and ethics, some residual content clustering is expected. The decisive evidence for score interpretation came from the convergence of strong internal consistency, a viable general-factor model, and a well-fitting 2PL model rather than from any single fit threshold \citep{messick1995,kane2013,aera2014,hu1999}.

The failure of the correlated-domain and bifactor alternatives to produce admissible solutions also argues against over-fragmenting the instrument. The four blueprint areas clearly organise content coverage, but the present data do not support treating them as separate student scores. The total-score interpretation is therefore more defensible than domain-level reporting. This is a useful measurement result because it preserves the broad construct coverage of GLAT while keeping score reporting psychometrically parsimonious.

The 2PL results were especially favourable. The model improved substantially on Rasch and achieved CFI=.950, RMSEA=.062, and SRMR=.052, with discrimination values spanning a useful range and marginal reliability of .863. The 3PL fitted numerically better but required several extreme lower-asymptote estimates, making the added parameters difficult to interpret for a common four-option format. Retaining the 2PL therefore provides a strong balance between empirical fit and substantive interpretability. The test information function further showed useful precision around the centre of the national proficiency distribution, where most group-level comparisons are likely to be made.

Local dependence was limited to three of 190 item pairs. This concentration suggests a focused item-development opportunity rather than a general failure of the measurement model. Items 6, 13, and 18 can be examined in future revisions for overlapping cues or response processes, while the remaining item set provides broad coverage with little evidence of residual pairing above the review threshold.

\subsection{Comparability across Chinese student groups}

The within-China DIF results provide strong fairness-related evidence for the intended use of GLAT-CN. No item reached the prespecified practical DIF threshold for gender, first-generation status, study stage, discipline, AI-course exposure, or university type. Because the national sample was extremely large, the analysis had ample statistical power to identify very small item differences. Requiring a practical effect-size threshold ensured that negligible departures were not mistaken for meaningful item bias \citep{swaminathan1990,jodoin2001,zumbo1999}.

This pattern supports use of a common GLAT-CN total-score interpretation across the tested higher-education groups. It does not imply that every possible subgroup or future administration will be invariant, but it substantially strengthens the case for national research use because the score functioned comparably across the major demographic and educational groupings available in the survey.

\subsection{Relations with learning experience and self-perception}

Relations with other survey variables provided convergent and discriminant evidence. Learning-application breadth showed the largest positive bivariate association among the measured experience indicators ($\rho=.220$), while longer use duration, volitional use, continued-use intention, and broader model exposure were also positively related to GLAT-CN. Perceived learning burden showed a larger negative association ($\rho=-.331$). In the adjusted model, application breadth remained positively associated with GLAT-CN and burden remained negatively associated, while the model accounted for 21.1\% of individual score variance.

The course-group pattern provides additional known-groups evidence. Students reporting required AI coursework scored 1.15 raw points above students reporting no AI course, corresponding to $d=.227$ before adjustment and .136 SD after observed covariates and institutional clustering were considered. Elective-course differences were smaller. These results are compatible with GLAT-CN being sensitive to educationally relevant differences in exposure, although the cross-sectional design does not identify a causal course effect.

The weak relation between GLAT-CN and self-rated proficiency is particularly informative for construct interpretation. A performance-based measure should not be expected to duplicate self-confidence. Small negative associations with satisfaction and trust similarly indicate that higher GLAT-CN scores are not simply markers of more favourable attitudes towards generative AI. The pattern is therefore consistent with GLAT-CN assessing demonstrated knowledge and judgement that is related to experience and educational engagement while remaining distinct from subjective appraisal.

% \subsection{Role of the original English sample}

% The original English GLAT sample of 345 respondents was used as a historical benchmark rather than as a formal cross-language comparison group. This choice is methodologically important. Measurement-invariance or DIF results would be difficult to interpret when language is confounded with administration period, cohort, generative AI exposure, and educational context. Generative AI systems and higher-education practices changed rapidly between the English and Chinese administrations, so a difference between those samples could not be attributed uniquely to translation or language.

% The present validity argument therefore rests on evidence collected directly from the intended Chinese higher-education population. This design provides a clearer answer to the practical question addressed by the study: whether GLAT-CN functions as a reliable performance-based measure for Chinese higher-education students. Future bilingual work should recruit Chinese- and English-language groups concurrently under aligned administration conditions before testing formal cross-language equivalence or score linking \citep{meredith1993,vandenberg2000,putnick2016,wu2016}.

\subsection{Implications, limitations, and future research}

The principal practical implication is that GLAT-CN can support large-scale research and programme-level evaluation of demonstrated generative AI literacy in Chinese higher education. Its standardised 20-item format is short enough for national survey use, yet the present analyses show strong reliability, interpretable IRT parameters, stable subgroup functioning, and meaningful relations with educational experience. This combination makes GLAT-CN particularly useful when researchers need an objective complement to self-report measures.

Several boundaries remain important. First, GLAT-CN is performance-based at the level of scored knowledge and scenario judgements; it does not directly observe open-ended prompting, verification, revision, or interaction with a live generative AI system. Future studies should examine associations with authentic generative AI tasks to extend criterion-related validity. Second, the cross-sectional survey cannot establish that AI-course exposure causes higher scores or that lower burden results from higher literacy. Longitudinal and quasi-experimental studies are needed to evaluate sensitivity to instruction. Third, precision was greatest around the centre of the proficiency distribution, so high-stakes individual classification or diagnostic cut scores would require additional decision-consistency and standard-setting evidence. Finally, continued recalibration will be important as generative AI capabilities, terminology, and educational practices evolve.

These limitations define extensions of the validation programme rather than undermine the current result. For national group-level research in Chinese higher education, the evidence from reliability, structure, item response modelling, subgroup functioning, and relations with relevant educational variables converges on a favourable interpretation of the GLAT-CN total score.

\section{Conclusion}

The GLAT-CN is supported as a reliable, scalable performance-based assessment of generative AI literacy for group-level research and educational evaluation in Chinese higher education. In a nationally representative, regionally stratified sample of 312,329 students from 271 institutions, the total score showed strong classical and IRT reliability, stable results across response-quality decisions and random sample halves, an admissible general-factor representation, good 2PL fit and central-range precision, and no practically meaningful DIF across six major demographic and educational groupings. Relations with learning-application breadth, perceived burden, use experience, use intentions, and AI-course exposure provided additional convergent, discriminant, and known-groups evidence. GLAT-CN therefore offers a strong objective complement to self-report measures by assessing demonstrated knowledge and judgement rather than perceived competence alone. Its current evidential strength is greatest for total-score use in population research, institutional and programme evaluation, and low-stakes group comparison. Future work can extend this foundation through longitudinal studies, concurrent bilingual calibration, cognitive interviewing, and authentic generative AI performance tasks. Within its intended Chinese higher-education context, the present evidence supports GLAT-CN as a valid performance-based measure of generative AI literacy.

\section*{Data availability}

Respondent-level survey data are not publicly available because they contain direct and quasi-identifying information and are subject to institutional data-governance and privacy restrictions. Access requests are subject to approval by the relevant data custodians.

\section*{Declaration of competing interest}

The authors declare no competing interests.

\bibliographystyle{plainnat}
\bibliography{references}

\end{document}

\begin{CJK*}{UTF8}{gbsn}
\maketitle

\section{GLAT-CN instrument}

The following reproduces the complete GLAT-CN instrument administered in the national validation survey. Items are presented in their administered order and wording. Each item has four response options and one keyed correct answer. One point was awarded for each correct response, yielding a total score from 0 to 20.

\begingroup
\small
\setlength{\LTleft}{0pt}
\setlength{\LTright}{0pt}
\setlength{\tabcolsep}{5pt}
\renewcommand{\arraystretch}{1.10}
\begin{longtable}{@{}p{.055\linewidth}p{.815\linewidth}p{.07\linewidth}@{}}
\caption{Full GLAT-CN instrument (Simplified Chinese)}\label{tab:glatcn_full}\\
\toprule
\textbf{题号} & \textbf{题目与选项} & \textbf{答案} \\
\midrule
\endfirsthead
\multicolumn{3}{@{}l}{\textit{Table \ref{tab:glatcn_full} continued}}\\[0.3em]
\toprule
\textbf{题号} & \textbf{题目与选项} & \textbf{答案} \\
\midrule
\endhead
1 & 以下哪项对“生成式人工智能”描述最为准确？\par\smallskip \textbf{A.} 通过学习现有数据来创建文本、图像或音乐等新内容的人工智能。\par \textbf{B.} 一种旨在提高搜索引擎中数据检索速度和准确性的人工智能系统。\par \textbf{C.} 一种专注于实时翻译语言的人工智能形式。\par \textbf{D.} 主要用于管理和组织大型数据库的人工智能技术。 & \textbf{A} \\
\addlinespace[0.35em]
2 & 以下哪一个选项最能描述「大型语言模型 (LLM)」？\par\smallskip \textbf{A.} 它通过分析和总结大量网络内容来生成文本。\par \textbf{B.} 它根据前文语境预测下一个单词来生成文本。\par \textbf{C.} 它通过同时将输入文本翻译成多种语言来生成文本。\par \textbf{D.} 它通过使用预定义模板并填空来生成文本。 & \textbf{B} \\
\addlinespace[0.35em]
3 & 生成式人工智能可以在以下哪项任务中达到较高的准确率？\par\smallskip \textbf{A.} 预测股市走势\par \textbf{B.} 在复杂情境中做出道德决策\par \textbf{C.} 诊断罕见疾病\par \textbf{D.} 根据提示生成类似人类风格的文本 & \textbf{D} \\
\addlinespace[0.35em]
4 & 在生成式人工智能的语境中，“零样本学习”是什么？\par\smallskip \textbf{A.} 在没有任何数据的情况下训练模型。\par \textbf{B.} 模型在没有针对特定任务进行训练的情况下完成该任务的能力。\par \textbf{C.} 一种将模型训练时间缩短为零的方法。\par \textbf{D.} 用来生成合成训练数据的一种技术。 & \textbf{B} \\
\addlinespace[0.35em]
5 & 以下哪一项是基于提示进行文本生成时可能遇到的挑战？\par\smallskip \textbf{A.} 语言模型只能生成二元输出。\par \textbf{B.} 需要大量标注过的数据来训练模型。\par \textbf{C.} 如何撰写能准确捕捉所需上下文和细微差别的提示。\par \textbf{D.} 需要复杂的特征工程。 & \textbf{C} \\
\addlinespace[0.35em]
6 & 在大语言模型（LLM）的语境中，“词元（token）”一词指的是什么？\par\smallskip \textbf{A.} 词元是文本的一个单元，如单词或子单词，模型会单独处理。\par \textbf{B.} 词元是分配给每个与语言模型交互的用户的唯一标识符。\par \textbf{C.} 词元是用于验证对语言模型的API请求的安全措施。\par \textbf{D.} 词元是给予为训练语言模型贡献有价值数据的用户的奖励。 & \textbf{A} \\
\addlinespace[0.35em]
7 & 以下哪项不是人工智能被视为通用人工智能（AGI）的要求？\par\smallskip \textbf{A.} 无需人工干预即可学习和适应新任务的能力。\par \textbf{B.} 具备在各个领域以类似人类的熟练程度执行任务的能力。\par \textbf{C.} 能够准确无误地预测未来事件。\par \textbf{D.} 理解和生成自然语言的能力。 & \textbf{C} \\
\addlinespace[0.35em]
8 & 检索增强生成（RAG）如何增强大语言模型（LLM）的能力？\par\smallskip \textbf{A.} 通过改进其语法和句法。\par \textbf{B.} 通过为其提供实时且相关的数据。\par \textbf{C.} 通过提高其计算速度。\par \textbf{D.} 通过使其能够理解多种语言。 & \textbf{B} \\
\addlinespace[0.35em]
9 & 使用生成式人工智能撰写营销文案时，以下哪种策略最不可能有效？\par\smallskip \textbf{A.} 向人工智能提供有关目标受众的信息。\par \textbf{B.} 要求人工智能包含独特的卖点和优势。\par \textbf{C.} 要求人工智能使用具有说服力的语言技巧。\par \textbf{D.} 向人工智能提供一份竞争对手的产品清单。 & \textbf{D} \\
\addlinespace[0.35em]
10 & 在部署客户服务聊天机器人后，你发现它经常提供有关公司政策的过时信息。为解决此问题，最佳做法是什么？\par\smallskip \textbf{A.} 实施用户反馈机制，让用户可以标记过时信息进行审查。\par \textbf{B.} 定期更新聊天机器人的训练数据，以纳入最新的公司政策。\par \textbf{C.} 建立一个系统，将复杂或与政策相关的查询升级到人工客服以获得准确回复。\par \textbf{D.} 对聊天机器人的性能指标进行全面审查，以找出可改进之处。 & \textbf{B} \\
\addlinespace[0.35em]
11 & 假设你有一个大型电子邮件数据集，并且你想构建一个基于此数据集回答问题的应用程序。以下哪种场景最能说明使用检索增强生成（RAG）相对于单纯提示（即不使用RAG）的优势？\par\smallskip \textbf{A.} 你需要根据电子邮件内容生成创意写作作品。\par \textbf{B.} 你希望确保模型即使从未见过类似问题也能回答问题。\par \textbf{C.} 你要回答的问题需要从电子邮件数据集中不同部分获取特定信息。\par \textbf{D.} 你想减小语言模型的规模以节省计算资源。 & \textbf{C} \\
\addlinespace[0.35em]
12 & 作为学生，使用大型语言模型（LLM）为作业收集信息时，你应该如何对待它提供的信息？\par\smallskip \textbf{A.} 由于大语言模型的回答比从网络上找到的任何信息都更可信，所以可直接使用而无需进一步验证。\par \textbf{B.} 虽然大语言模型的回答通常比互联网来源更可信，但仍需用其他可靠来源验证信息。\par \textbf{C.} 大语言模型的回答并不一定比网络资源更可信，你应该与其他可信参考资料进行交叉比对。\par \textbf{D.} 由于大语言模型依赖过时数据，所以它的回答不如网络资源可信。 & \textbf{C} \\
\addlinespace[0.35em]
13 & “大语言模型不太可能实时准确总结最新的金融市场趋势。”此说法是对还是错？\par\smallskip \textbf{A.} 对，因为大语言模型的数据可能由于其知识截止时间而过时。\par \textbf{B.} 对，因为大语言模型不擅长处理数字和结构化数据。\par \textbf{C.} 错，因为大语言模型会频繁更新其知识库。\par \textbf{D.} 错，因为大语言模型能够自动合成最新的市场数据。 & \textbf{A} \\
\addlinespace[0.35em]
14 & 某生成式人工智能工具提供了一篇研究报告的摘要，其中指出：「研究发现，8-12 岁儿童的屏幕使用时间增加，与注意力持续时间降低直接相关。」接下来你应该怎么做？\par\smallskip \textbf{A.} 因为人工智能工具通常是可靠的，所以接受该摘要为准确信息。\par \textbf{B.} 要求人工智能提供有关研究方法和结果的更多细节。\par \textbf{C.} 将摘要与原始研究论文进行交叉核对。\par \textbf{D.} 使用另一个人工智能工具生成摘要进行比较，并评估两个摘要之间的一致性。 & \textbf{C} \\
\addlinespace[0.35em]
15 & 在查看一段知名公众人物发表争议性言论的视频时，以下哪个特征能确认该视频不是由人工智能生成的？\par\smallskip \textbf{A.} 公众人物的声音听起来像他们本人。\par \textbf{B.} 该视频看起来制作专业且精良。\par \textbf{C.} 视频质量高且过渡流畅。\par \textbf{D.} 以上都不是。 & \textbf{D} \\
\addlinespace[0.35em]
16 & 当生成式人工智能系统用于筛选求职申请时，在招聘决策的质量和公平性方面可能会出现什么问题？\par\smallskip \textbf{A.} 人工智能系统可能会忽略申请人独特的成就和课外实践。\par \textbf{B.} 人工智能系统可能会误解简历中的轻微格式差异。\par \textbf{C.} 人工智能系统可能无法有效处理以各种语言提交的申请。\par \textbf{D.} 人工智能系统可能会强化历史招聘数据中存在的现有偏见。 & \textbf{D} \\
\addlinespace[0.35em]
17 & “在一家医疗初创公司中，一个准确的人工智能模型提供了治疗建议，但医生并不信任该结果，因为他们无法理解模型得出结论的过程。”这个情景说明了什么核心问题？\par\smallskip \textbf{A.} 人工智能模型使用了过时的训练数据。\par \textbf{B.} 训练数据集缺乏足够的多样性。\par \textbf{C.} 输入的治疗指南不正确。\par \textbf{D.} 此人工智能模型具有黑箱的特点。 & \textbf{D} \\
\addlinespace[0.35em]
18 & 一位记者在商业文章中使用人工智能生成的图像，可能会涉及哪些潜在的版权问题？\par\smallskip \textbf{A.} 记者需要查看他们使用的人工智能工具的许可政策。\par \textbf{B.} 人工智能生成的图像可自动免费使用，无任何限制。\par \textbf{C.} 记者必须支付标准许可费用才能使用人工智能生成的图像。\par \textbf{D.} 由于该图像是由人工智能生成的，因此不能在任何商业环境中使用。 & \textbf{A} \\
\addlinespace[0.35em]
19 & 我们是否应该对生成式人工智能输出的内容施加限制？\par\smallskip \textbf{A.} 是，以减少使用这些技术所需的计算资源。\par \textbf{B.} 是，以防止有害或误导性内容的传播。\par \textbf{C.} 否，因为这会阻碍技术创新和创造力。\par \textbf{D.} 否，因为用户应该有自由访问所有生成内容的权利。 & \textbf{B} \\
\addlinespace[0.35em]
20 & 向基于云的生成式人工智能工具发送个人信息几乎没有隐私问题。\par\smallskip \textbf{A.} 对，因为在传输过程中这些信息会被复杂算法加密。\par \textbf{B.} 对，因为生成式人工智能工具是黑箱系统，即使在模型训练中使用了个人信息，也无法输出这些信息。\par \textbf{C.} 错，因为生成式人工智能工具在训练时使用的是未加密数据，且可能根据其概率机制输出私密信息\par \textbf{D.} 错，因为量子计算技术的进步能够轻易破解加密数据 & \textbf{C} \\
\bottomrule
\end{longtable}
\endgroup

\clearpage

\section{Validation evidence map}

Table~\ref{tab:evidence} summarises the correspondence between each research question, analytic sample, analysis, and score inference.

\small
\begin{longtable}{p{.04\linewidth}p{.16\linewidth}p{.20\linewidth}p{.23\linewidth}p{.19\linewidth}}
\caption{Research-question evidence map}\label{tab:evidence}\\
\toprule
RQ & Evidence target & Analytic sample & Primary analysis & Score inference \\
\midrule
\endfirsthead
\toprule
RQ & Evidence target & Analytic sample & Primary analysis & Score inference \\
\midrule
\endhead
1 & Score quality, reliability, and response-quality stability & Primary, 2-SD, all-response, and alternative fixed-time Chinese samples & CTT, distributions, KR-20, SEM, random halves & Reliability and stability of the total score \\
2 & Internal structure, item functioning, and precision & Primary and 2-SD Chinese samples & Categorical CFA, Rasch/2PL/3PL, RMSD, Q3, test information & General total-score interpretation and precision \\
3 & Within-China item comparability & Six demographic and educational groupings & Logistic DIF with statistical and practical criteria & Comparability across tested Chinese student groups \\
4 & Relations with other survey variables & Primary sample clustered in 271 institutions & Spearman correlations, known groups, cluster-robust regression, ICC & Convergent, discriminant, and known-groups evidence \\
\bottomrule
\end{longtable}
\normalsize

The original English GLAT sample ($N=345$) served only as a historical reference to the source instrument. Because the English and Chinese administrations were non-concurrent, it was not used for formal cross-language invariance, DIF, or score-equating inferences.

\section{National sample and scoring quality}

The national survey obtained 318,620 complete and scorable GLAT-CN responses from 273 higher-education institutions. The sampling design used regional stratification with approximately balanced representation across eastern, central, north-eastern, and western China. After the primary response-quality procedure, 312,329 students from 271 institutions were retained. The regional shares in the primary sample were 26.8\%, 26.7\%, 23.6\%, and 22.9\%, respectively.

GLAT-CN totals were calculated directly from the 20 item responses using the Chinese scoring key. All completed response sets mapped to the key and all reconstructed totals fell within the possible range of 0--20.

\section{Response-quality procedure and sample flow}

The primary response-quality procedure removed completion times outside the 0.5th and 99.5th percentiles, log-transformed retained times, screened observations beyond 3 SD, and excluded responses faster than one-third of the overall median. Table~\ref{tab:flow} reports the retained samples.

\begin{table}[H]
\centering
\caption{Response-quality sample flow}
\label{tab:flow}
\begin{tabular}{lrrr}
\toprule
Sample & Retained $N$ & Retained (\%) & Institutions \\
\midrule
Completed and scorable responses & 318,620 & 100.0 & 273 \\
Primary 3-SD procedure & 312,329 & 98.0 & 271 \\
Two-SD sensitivity & 304,216 & 95.5 & -- \\
Alternative 180-second and long-string screen & 236,754 & 74.3 & -- \\
\bottomrule
\end{tabular}
\end{table}

The 0.5th percentile was 111 seconds, the 99.5th percentile 2,432 seconds, the median 343 seconds, the one-third-median threshold 114.33 seconds, the trimmed log-time mean 5.8657, and the trimmed log-time SD .6854. The 2-SD sensitivity changed only the final log-time threshold.

\section{Classical item and domain statistics}

Table~\ref{tab:item} reports the classical item statistics together with independently estimated 2PL parameters and RMSD values. The strongest item-total relations occurred for Items 17, 7, 9, 15, 16, and 14. Lower item-total relations were concentrated in Items 1 and 6, but deleting either item changed KR-20 by only .002.

\small
\begin{longtable}{rp{.25\linewidth}rrrrrr}
\caption{GLAT-CN classical and 2PL item statistics}\label{tab:item}\\
\toprule
Item & Content domain & $p$ & $r_{it}$ & KR-20 if deleted & $a$ & $b$ & RMSD \\
\midrule
\endfirsthead
\toprule
Item & Content domain & $p$ & $r_{it}$ & KR-20 if deleted & $a$ & $b$ & RMSD \\
\midrule
\endhead
1 & Knowledge and understanding & .755 & .197 & .864 & .457 & -2.585 & .083 \\
2 & Knowledge and understanding & .255 & .336 & .859 & .930 & 1.341 & .117 \\
3 & Knowledge and understanding & .680 & .452 & .855 & 1.844 & -.669 & .069 \\
4 & Knowledge and understanding & .624 & .328 & .860 & .960 & -.653 & .074 \\
5 & Knowledge and understanding & .565 & .412 & .857 & 1.252 & -.307 & .074 \\
6 & Knowledge and understanding & .531 & .217 & .864 & .408 & -.323 & .170 \\
7 & Knowledge and understanding & .430 & .610 & .849 & 2.333 & .142 & .046 \\
8 & Knowledge and understanding & .589 & .412 & .857 & 1.257 & -.410 & .053 \\
9 & Use and application & .392 & .591 & .850 & 2.077 & .286 & .048 \\
10 & Use and application & .498 & .426 & .856 & 1.235 & -.032 & .064 \\
11 & Use and application & .411 & .485 & .854 & 1.436 & .298 & .050 \\
12 & Evaluation and creation & .410 & .545 & .852 & 1.795 & .253 & .038 \\
13 & Evaluation and creation & .597 & .303 & .861 & .626 & -.699 & .146 \\
14 & Evaluation and creation & .341 & .562 & .851 & 1.854 & .500 & .046 \\
15 & Evaluation and creation & .541 & .587 & .850 & 2.602 & -.197 & .072 \\
16 & Ethics & .311 & .583 & .850 & 1.983 & .595 & .038 \\
17 & Ethics & .313 & .630 & .849 & 2.363 & .535 & .046 \\
18 & Ethics & .485 & .342 & .860 & .704 & .078 & .177 \\
19 & Ethics & .567 & .463 & .855 & 1.521 & -.298 & .047 \\
20 & Ethics & .483 & .547 & .851 & 1.950 & -.009 & .045 \\
\bottomrule
\end{longtable}
\normalsize

The content-domain summaries supported use of the total score rather than independent subscores. Knowledge and understanding contained eight items ($M=4.43$, $SD=1.97$, KR-20=.609), use and application three items ($M=1.30$, $SD=1.07$, KR-20=.542), evaluation and creation four items ($M=1.89$, $SD=1.32$, KR-20=.605), and ethics five items ($M=2.16$, $SD=1.61$, KR-20=.685).

\section{Factor-model diagnostics}

The one-factor model was admissible and stable across the primary and 2-SD samples. Primary CFI, TLI, RMSEA, and SRMR were .923, .914, .066, and .074; the 2-SD values were .920, .910, .067, and .075.

The correlated-domain solution was non-admissible because factor correlations ranged from .940 to 1.040, with three exceeding 1.0. The bifactor information matrix could not be inverted and standard errors were unavailable. These results supported the broad total-score interpretation over separate domain-score reporting.

\section{IRT model selection and local dependence}

The 2PL substantially improved on Rasch and provided interpretable parameters. The 3PL improved numerical fit but estimated lower asymptotes with a mean of .155 and a range from .001 to .689. The 2PL was therefore retained as the operational model because it combined good fit with parameter interpretability.

\begin{table}[H]
\centering
\caption{GLAT-CN limited-information IRT model fit}
\begin{tabular}{lrrrrrr}
\toprule
Model & RMSEA & SRMR & CFI & TLI & AIC & BIC \\
\midrule
Rasch & .090 & .108 & .881 & .880 & 7,171,516 & 7,171,739 \\
2PL & .062 & .052 & .950 & .945 & 7,010,826 & 7,011,252 \\
3PL & .049 & .047 & .972 & .964 & 6,866,906 & 6,867,545 \\
\bottomrule
\end{tabular}
\end{table}

The local-dependence results were concentrated in three of the 190 possible item pairs. Mean Q3 was $-.039$, median Q3 $-.049$, and maximum Q3 .279. Items 13--18 had Q3=.279, Items 6--18 had .248, and Items 6--13 had .239.

\section{Within-China DIF}

No item met the joint statistical and practical DIF review rule. Table~\ref{tab:withindif} shows that every maximum $\Delta R^2$ remained below .01.

\begin{table}[H]
\centering
\caption{Within-China logistic DIF summary}
\label{tab:withindif}
\begin{tabular}{lrrl}
\toprule
Grouping & Categories & Maximum $\Delta R^2$ & Review-flagged items \\
\midrule
Gender & 2 & .0045 & None \\
First-generation status & 2 & .0009 & None \\
Study stage & 5 & .0067 & None \\
Discipline & 14 & .0074 & None \\
AI-course exposure & 3 & .0037 & None \\
University type & 2 & .0042 & None \\
\bottomrule
\end{tabular}
\end{table}

\section{Relations with other survey variables and known groups}

The relations with other survey variables were differentiated in ways consistent with a performance-based measure. Learning-application breadth, duration, volitional use, and continued-use intention showed positive associations with GLAT-CN, while perceived learning burden showed a larger negative association. Self-rated proficiency was essentially unrelated to the performance-based score.

\begin{table}[H]
\centering
\caption{Spearman correlations with GLAT-CN total score}
\label{tab:external}
\begin{tabular}{lrr}
\toprule
Survey variable & $\rho$ & Approximate 95\% CI \\
\midrule
Models-used breadth & .082 & [.078, .085] \\
Use duration & .126 & [.122, .129] \\
Use frequency & .069 & [.065, .072] \\
Satisfaction & -.067 & [-.070, -.063] \\
Trust & -.052 & [-.056, -.049] \\
Self-rated proficiency & -.004 & [-.008, -.001] \\
Learning-application breadth & .220 & [.217, .223] \\
Perceived burden & -.331 & [-.334, -.328] \\
Volitional use & .127 & [.124, .131] \\
Continued-use and exploration intention & .132 & [.129, .136] \\
\bottomrule
\end{tabular}
\end{table}

The known-group results followed the expected course-exposure ordering. The no-course group contained 177,737 students ($M=9.43$, $SD=4.87$), the elective group 53,074 ($M=9.73$, $SD=5.10$, $d=.061$), and the required group 81,518 ($M=10.57$, $SD=5.39$, $d=.227$). Institution-cluster-robust adjusted differences relative to no course were .094 SD for elective and .136 SD for required course exposure.

\section{Score-use interpretation}

The accumulated evidence supports use of the GLAT-CN total score for group-level research, population description, and educational programme evaluation in Chinese higher education. Separate domain scores are not recommended because the four content areas do not form sufficiently distinct psychometric scales. High-stakes individual classification would require additional evidence on conditional precision, decision consistency, and defensible cut scores. The original English sample is a historical benchmark only; direct cross-language score comparison requires future concurrent bilingual calibration.

\end{CJK*}